# A standardized schema for automated meta-analysis of white-matter tracts literature

Stephen Kiilu[1,*], Kimberly L. Ray[1,*], Austin J. Leigh[1], Franco Pestilli[1,2]

1 Department of Psychology, The University of Texas at Austin, Austin, Texas, USA

2 Department of Neuroscience, Center for Perceptual Systems, Center for Learning and Memory, The University of Texas at Austin, Austin, Texas, USA

* These authors contributed equally to this work.

## Abstract

Coordinated communication between cortical regions relies on white matter (WM) structural connectivity, which makes up half of human brain volume and is vital for understanding development, aging, and disease. Advances in diffusion MRI (dMRI) and tractography allow in vivo mapping of major WM tracts across individuals. However, rapid literature growth and a lack of standardized reporting hinder automated information extraction. To address this, we developed a schema-based, LLM-driven WM extraction framework featuring a harmonized tract vocabulary derived from atlases, pipelines (e.g., TractSeg), and biomedical ontologies (Uberon, SNOMED CT). Evaluated on a manually annotated dataset of PubMed articles on dementia, our framework significantly improved tract extraction $F_1$ scores by up to 18% across four of five LLMs (all $q < 0.001$). This demonstrates that vocabulary-guided LLM extraction can scale WM research synthesis, advancing large-scale meta-analysis.

## 1. Main

The human brain depends on coordinated communication between specialized cortical regions through an extensive network of white-matter pathways (Catani et al., 2012; Mesulam, 1998). White matter (WM) constitutes approximately half of brain volume and contains myelinated axons organized into bundles, or tracts (Fields, 2008). Although cognitive neuroscience has historically emphasized the computational functions of gray matter (Filley, 1998), advances in diffusion magnetic resonance imaging (dMRI) have enabled the non-invasive investigation of white-matter organization in vivo (Catani et al., 2012; Filley & Fields, 2016). This work has established that cognitive function depends not only on regional activity but also on the microstructural properties and integrity of the pathways connecting brain regions (Fields, 2008; Filley & Fields, 2016; Vernooij et al., 2009). dMRI characterizes tissue microstructure by measuring the diffusion of water, which is constrained by cellular membranes, axons, myelin and other tissue components (Beaulieu, 2002). Models such as diffusion tensor imaging (DTI) estimate the directional dependence of diffusion within each voxel (Basser et al., 1994). Derived measures, including fractional anisotropy (FA), can reveal differences in white-matter tissue organization that are not apparent in conventional anatomical images. Tractography extends these measurements by estimating trajectories consistent with local diffusion orientations, thereby enabling the reconstruction and analysis of major white-matter pathways (Jeurissen et al., 2019).

The neuroimaging literature has expanded rapidly over recent decades (Chaki & Deshpande, 2026), making it increasingly difficult for researchers to identify, compare and synthesize relevant findings (Landhuis, 2016; Poldrack & Yarkoni, 2016; Radua & Mataix-Cols, 2012; Figure 1). Knowledge synthesis methods have therefore become important tools for extracting evidence from large scientific literatures. In functional magnetic resonance imaging, platforms such as Neurosynth use rule-based and natural-language processing methods to aggregate findings reported as standardized stereotaxic coordinates (Dockès et al., 2020; Yarkoni et al., 2011). In addition to methods, reporting recommendations from community organizations, including those developed by the Committee on Best

Practices in Data Analysis and Sharing (COBIDAS), further promote the presentation of coordinates and statistical results in structured and interpretable formats (Nichols et al., 2017). These developments have helped advance methods for fMRI meta-analysis (Fox et al., 2014; Müller et al., 2018; Samartsidis et al., 2017).

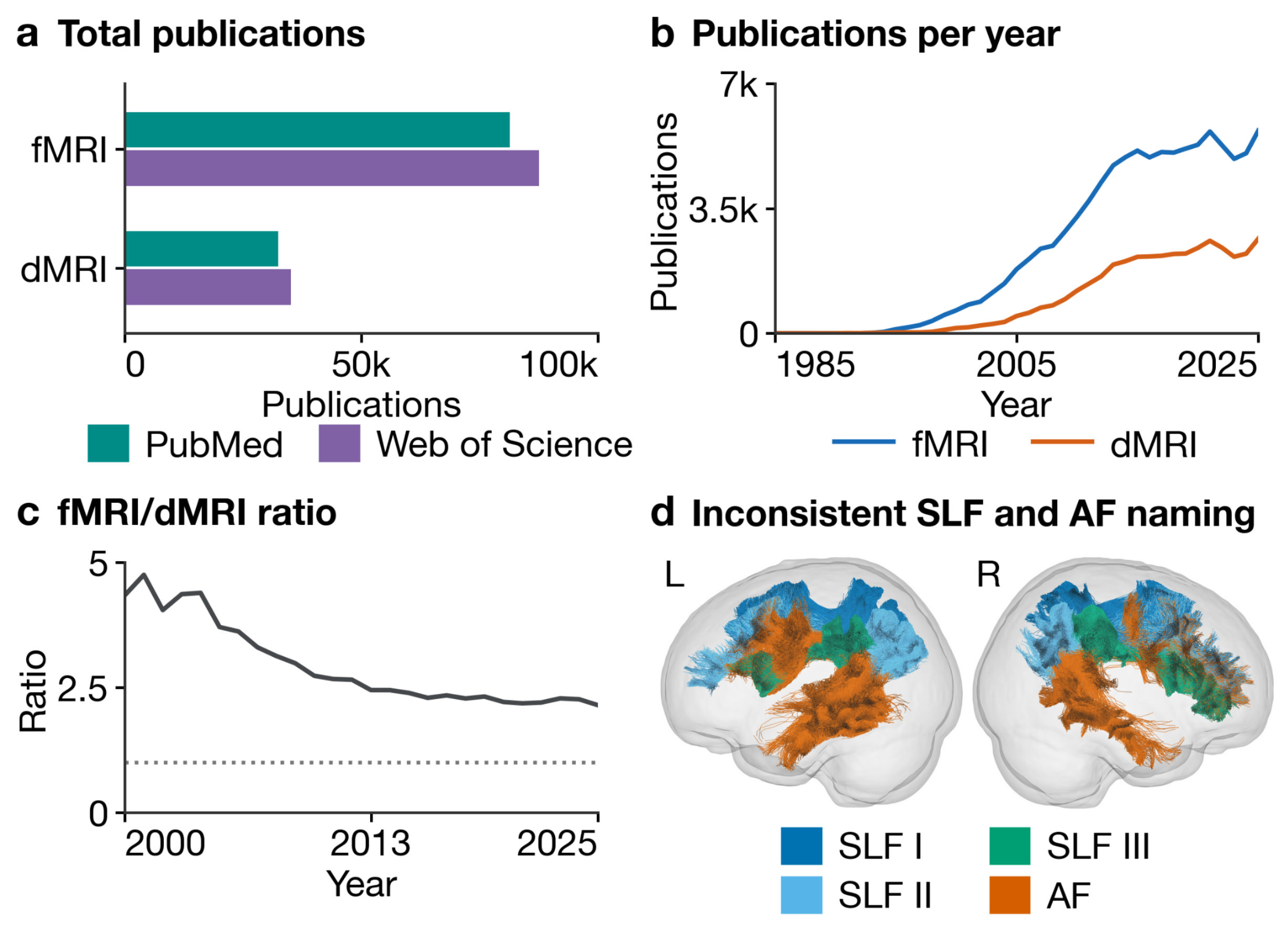

**Figure 1: The white matter literature is growing fast, but inconsistent tract naming persists. a,** Total fMRI and dMRI publications in PubMed and Web of Science, 1985–2025. **b**, fMRI and dMRI publications per year in PubMed. **c,** fMRI/dMRI publication ratio in PubMed; dotted line, equal counts. The ratio fell from about 4.3 in 2000 to about 2.1 in 2025, showing that dMRI publications have grown faster than fMRI publications over the past 25 years. **d**, The same bundles are named differently across studies. Some authors divide the superior longitudinal fasciculus (SLF) into SLF I–III and treat the arcuate fasciculus (AF) as a separate tract (Thiebaut de Schotten et al., 2011); others count the AF as a fourth subdivision, SLF IV (Makris et al., 2005). Tracts were delineated with TractSeg (Wasserthal et al., 2018) in the left (L) and right (R) hemispheres. Searches for a–c were run in July 2026; queries are in Supplementary Table S1.

Although the WM literature has grown at a higher rate compared to functional neuroimaging over the last 25 years (Figure 1c), as of today, there is no automated framework for extracting WM findings from published studies. Currently, WM meta analyses instead rely on existing coordinate based meta analysis approaches (Ellison-Wright & Bullmore, 2009; Peters et al., 2012; Radua & Mataix-Cols, 2012; Vitolo et al., 2017), which require peak coordinates reported in standard space. This presents two problems. First, the coordinates are derived from voxelwise analyses such as tract-based spatial statistics (TBSS; Smith et al., 2006), with findings along continuous WM pathways represented as a set of peak coordinates and tract labels inferred from an atlas rather than from reconstructed bundles (Bach et al., 2014). Second, because these methods require findings to be reported as spatial coordinates, they cannot incorporate the overwhelming number of studies that report results only for predefined anatomical structures, such as tractography studies reporting effects for entire WM tracts.

Additionally, unlike fMRI studies, WM studies lack a standard reporting format. Findings are commonly reported as microstructural measurements associated with particular WM tracts, regions or tract segments, often embedded in narrative text rather than structured tables. Studies also vary substantially in methods and reporting—different diffusion models, different metrics (Jones, Knösche, et al., 2013), and different segmentation tools, each with its own tract definitions (Maffei et al., 2021; Wasserthal et al., 2018; Yeatman et al., 2012). These problems are compounded by substantial variation in WM nomenclature and anatomical delineation (Rheault et al., 2020; Schilling et al., 2021). The same pathway may be described using different names, whereas a shared anatomical label may refer to different tract definitions. For example, the cingulum bundle is referred to as either the “cingulum” or “cingulum bundle” and may be represented as a single pathway or divided into anatomically distinct components (Bubb et al., 2018). Some studies define five subdivisions of the cingulum tract (Wu et al., 2016), whereas others distinguish dorsal, ventral, parahippocampal or subgenual segments (Jones, Christiansen, et al., 2013). Such inconsistencies make it difficult to determine whether findings reported under different labels concern equivalent anatomical structures (Bullock et al., 2022). As a result, heterogeneous terminology, variable tract delineation and unstructured reporting present substantial barriers to automated synthesis across WM studies.

Large language models (LLMs), trained on extensive text corpora, offer a potential approach to extracting structured information from this unstructured literature (Dagdelen et al., 2024; Dunn et al., 2022). LLMs can perform information extraction in zero-shot or few-shot settings, reducing the need to train task-specific models on large, labelled datasets (Polak & Morgan, 2024). Unlike rule-based systems, they can interpret contextual information, accommodate linguistic variation and follow multistep extraction instructions. Recent evidence suggests that LLMs can approach the performance of trained human annotators when extracting methodological metadata from functional neuroimaging publications (Turner et al., 2025). Nevertheless, the lack of standardization in reporting WM findings, variable WM delineation and nomenclature (reported above) limit their application to WM research. Applications of LLMs to neuroimaging literature synthesis have focused primarily on fMRI, whose standardized coordinate-based reporting facilitates automated extraction (Kent et al., 2026). As of today, WM research remains largely unaddressed, and no existing approaches combine LLM-based extraction with the domain knowledge required to reconcile the nomenclature and anatomical inconsistencies characteristic of tractography studies. Consequently, synthesis of the WM literature remains largely manual and difficult to scale.

## 2. Results

We first wanted to establish how well modern LLMs can successfully extract WM-related research findings from the published literature. To do so, we curated and labelled 622 articles pertaining to dementia and WM from PubMed, which we refer to as the corpus (see Methods). In general, research articles are published as unstructured text, typically in PDF form, which is not directly usable as LLM input. To obtain structured information from WM articles, our pipeline first converted each article into machine-readable JSON text, preserving the conventional section order (Abstract, Introduction, Methods, Results, and Discussion). We then fed this text to the model together with a prompt containing the WM extraction schema, which defined each variable to extract, its expected input, and its output format. To assess how well the models could extract structured information from WM research articles, we evaluated five models on six fields using the full text of the articles in our corpus and compared their outputs against reference annotations. These fields spanned both single-label article classification (article type, study population, use of DTI, dementia focus) and multi-label extraction (disorders studied, white matter tracts studied). All five models achieved higher $F_1$ scores for the less complex single-label fields than for the more complex multi-label fields (Supplementary Figure S1). $F_1$ scores exceeded 0.96 for study population, use of DTI, and article type, but were lower for dementia focus (0.783–0.835; Table 1). Multi-label extraction remained more challenging, with lower $F_1$ scores and greater variation across models. $F_1$ scores ranged from 0.553 to 0.608 for disorders studied and from 0.523 to 0.627 for white matter tracts. GPT-5.6-luna achieved the highest observed $F_1$ for both fields: 0.608 (95% CI [0.572, 0.642]) for disorders and 0.627 (95% CI [0.604, 0.649]) for tracts. The largest observed spread across models occurred in tract extraction, where GPT-4o-mini scored 0.523 and the four GPT-5 models scored between 0.554 and 0.627. Overall, although LLMs are improving, our results demonstrate that there is still substantial room for improvement in capturing unstructured information from articles.

| Extraction field | GPT-4o-mini | GPT-5-mini | GPT-5.4-mini | GPT-5.4-nano | GPT-5.6-luna |
| --- | --- | --- | --- | --- | --- |
| Article type | 0.969 [0.955, 0.982] | 0.979 [0.968, 0.990] | 0.979 [0.968, 0.990] | 0.978 [0.966, 0.989] | 0.977 [0.965, 0.989] |
| Study population | 0.997 [0.993, 0.999] | 0.996 [0.992, 0.999] | 0.998 [0.996, 1.000] | 0.995 [0.991, 0.998] | 0.998 [0.996, 1.000] |
| Use of DTI | 0.990 [0.984, 0.995] | 0.990 [0.984, 0.995] | 0.994 [0.989, 0.998] | 0.988 [0.981, 0.994] | 0.994 [0.989, 0.998] |
| Dementia focus | 0.795 [0.764, 0.824] | 0.835 [0.808, 0.861] | 0.806 [0.775, 0.835] | 0.783 [0.750, 0.813] | 0.807 [0.778, 0.836] |
| Disorders studied | 0.553 [0.514, 0.592] | 0.561 [0.527, 0.594] | 0.601 [0.565, 0.637] | 0.584 [0.548, 0.620] | 0.608 [0.572, 0.642] |
| White matter tracts studied | 0.523 [0.495, 0.551] | 0.598 [0.574, 0.623] | 0.599 [0.573, 0.625] | 0.554 [0.526, 0.581] | 0.627 [0.604, 0.649] |

**Table 1: LLM extraction performance across six target fields.** Five models were evaluated using the full text of 622 research articles. The reported values represent $F_1$ scores with 95% confidence intervals estimated from 10,000 bootstrap resamples at the article level. The evaluated fields comprise four single-label variables (article type, study population, use of DTI, and dementia focus) and two multi-label variables (disorders studied and white matter tracts studied). Scores were highest for study design, study population, and DTI methodology, whereas disorders and white matter tracts were more challenging to extract.

Because of the potential for improvement, we designed a schema and vocabulary to improve on the current best performance (see Methods). The idea is that naming WM tracts consistently across the literature should facilitate information extraction. In our corpus, 84 WM tracts were labelled, and several of these had multiple name variants, some as many as ten. Without a schema, such variants create ambiguity for the LLMs and increase token use and cost. For example, the corticospinal tract appears as corticospinal tract, CST, pyramidal tract and corticospinal fibers, the internal capsule appears as internal capsule, IC and the Latin capsula interna. Our goal here is to evaluate whether the addition of a schema to map the WM tract name variants would help the LLMs disambiguate all possibilities and improve performance and efficiency.

We evaluated LLM performance with and without a curated vocabulary of WM tract names (see Methods 4.3, Developing a white matter nomenclature schema). Providing the controlled vocabulary improved tract extraction for every GPT-5 model tested (Figure 2a). WM tract $F_1$ improved from 0.598 to 0.657 for GPT-5-mini ($\Delta F_1 = +0.059$, 95% CI [+0.043, +0.076]), from 0.599 to 0.667 for GPT-5.4-mini ($\Delta F_1 = +0.069$, 95% CI [+0.049, +0.089]), from 0.627 to 0.670 for GPT-5.6-luna ($\Delta F_1 = +0.042$, 95% CI [+0.026, +0.060]), and from 0.554 to 0.654 for GPT-5.4-nano ($\Delta F_1 = +0.100$, 95% CI [+0.077, +0.124]). The largest relative improvement in $F_1$ was 18.0% for GPT-5.4-nano. All four improvements were significant after Benjamini–Hochberg correction across the five comparisons ($q < 0.001$; Figure 2a). The improvement for GPT-4o-mini was not significant ($\Delta F_1 = +0.012$, 2.3%; 95% CI [−0.008, +0.031], $q = 0.24$). The vocabulary helped the models map tract names to canonical identifiers more consistently across the corpus and improved recall.

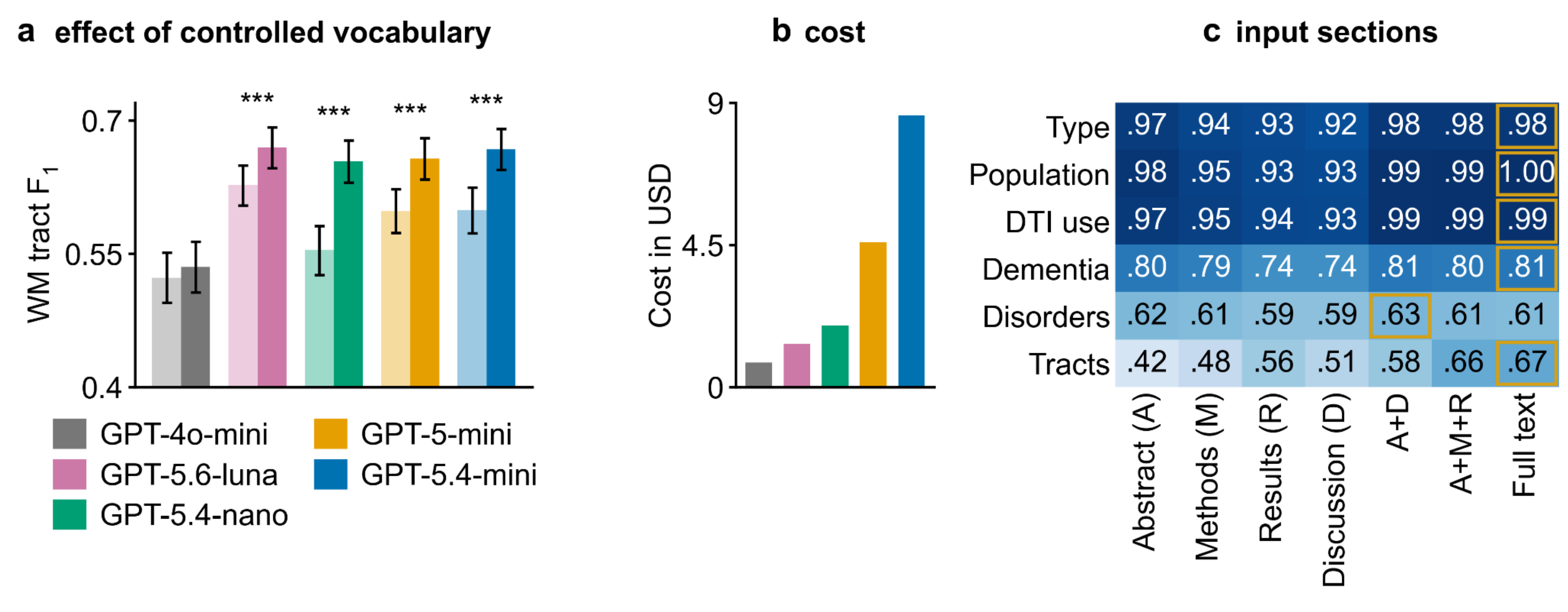

**Figure 2: A controlled vocabulary improves LLM extraction of white matter tracts.** **a,** Effect of the controlled vocabulary on WM tract $F_1$. The vocabulary improved $F_1$ for all five models, significantly for the four GPT-5 models (***$q < 0.001$; paired bootstrap, Benjamini–Hochberg-corrected across five comparisons); the gain for GPT-4o-mini was not significant ($q = 0.24$). Lighter bars, without vocabulary; darker bars, with vocabulary; error bars, 95% bootstrap confidence intervals (CIs). **b,** Estimated API cost (US$) of extracting the 622-article corpus with the vocabulary; colours as in a. GPT-5.6-luna had the highest tract $F_1$ point estimate (a) at about one-sixth the cost of GPT-5.4-mini (US$1.38 vs US$8.59). **c,** $F_1$ for GPT-5.6-luna with the vocabulary, given individual article sections, combinations of sections or the full text as input. Rows, extraction fields (article type, study population, use of DTI, dementia focus, disorders studied and WM tracts studied); gold borders, highest $F_1$ in each row. Article type, study population and use of DTI reach $F_1 \geq 0.97$ from the abstract alone, whereas tract $F_1$ rises from 0.42 with the abstract to 0.67 with the full text.

Because extraction at scale means processing thousands of articles, we also compared models on cost (Figure 2b). API usage is billed per token at model-specific rates, and reasoning models also bill the tokens they generate before answering, so cost depends on both a model's price and its verbosity. All models received the same prompts and article text, so we compared output tokens (including reasoning tokens) and estimated cost for the 622-article corpus. With the vocabulary, the four GPT-5 models reached similar $F_1$ (0.654–0.670) at very different costs. GPT-5.6-luna had the highest point estimate, generated the fewest output tokens of the GPT-5 models (756 per article, vs 1,385–2,815), and cost about one-sixth as much as GPT-5.4-mini, the most expensive model (US$1.38 vs US$8.59 for the 622 articles). GPT-5-mini generated the most output tokens (2,815 per article) without higher $F_1$. GPT-4o-mini was the cheapest (US$0.78) and generated the fewest tokens (212 per article), but had the lowest $F_1$ (0.535). Thus, higher cost did not translate into higher WM tract $F_1$.

We next asked which article sections the model needs. We gave GPT-5.6-luna, with the vocabulary, the abstract alone, individual sections, combinations of sections or the full text (Figure 2c; Supplementary Tables S3 and S4). How much text the model needed depended on the field. Study population, article type and use of DTI were extracted almost perfectly from the abstract alone ($F_1$ = 0.981, 0.967 and 0.971, respectively), and the full text improved these scores only slightly ($\Delta F_1$ = 0.011–0.023; all 95% CIs above zero). Tract extraction, by contrast, relied on the full text: $F_1$ rose from 0.418 with the abstract to 0.670 with the full text ($\Delta F_1 = 0.252$; 95% CI [0.209, 0.295]). Of the individual sections, Results was the most informative ($F_1 = 0.56$), and combining Abstract, Methods and Results (0.66) nearly matched full-text performance. For disorders studied and dementia focus, the full text offered no significant advantage over the abstract (disorders: 0.619 vs 0.608, $\Delta F_1 = -0.011$, 95% CI [−0.029, 0.008]; dementia focus: 0.803 vs 0.807, $\Delta F_1 = 0.004$, 95% CI [−0.018, 0.025]), and the best score for disorders came from Abstract + Discussion (0.625). In short, abstracts are sufficient for study-level metadata, whereas tract extraction requires the full text.

## 3. Discussion

Automated synthesis of the white matter (WM) literature has lagged behind functional neuroimaging for three reasons: tract-level findings are reported in narrative prose, tract names are used inconsistently, and there has been no reference standard against which extraction could be evaluated. We addressed these gaps with a manually annotated benchmark of 622 dementia dMRI articles, an ontology grounded vocabulary of 122 tract terms and an LLM extraction pipeline. All are released alongside the model predictions and evaluation code. LLMs extracted study metadata with high accuracy, but tract extraction was harder. Grounding extraction in the vocabulary improved tract $F_1$ for all four GPT-5 models.

Inconsistent WM tract naming is an obstacle to extracting WM findings. The arcuate fasciculus, for example, is treated as a separate tract by some authors and as the fourth subdivision of the superior longitudinal fasciculus by others (Makris et al., 2005). Without normalization, such variants are recorded as distinct labels. Providing the controlled vocabulary of WM tracts increased tract $F_1$ by 0.042–0.100 across the GPT-5 models (up to 18% for GPT-5.4-nano; $q < 0.001$) and improved recall. It also narrowed the range of $F_1$ across these models from 0.554–0.627 to 0.654–0.670. GPT-4o-mini did not benefit ($\Delta F_1 = +0.012$, $q = 0.24$). One interpretation is that the GPT-5 reasoning models use the vocabulary as a mapping target, resolving each extracted tract to a canonical entry, whereas GPT-4o-mini treats it as auxiliary context. Additionally, GPT-4o-mini, a non-reasoning model optimized for speed and cost, may lack the capability needed for complex tract extraction.

Scaling extraction to the entire literature introduces constraints around document access and costs. While abstracts are indexed for nearly all articles, full text is often restricted by publisher licensing; in our corpus, about two thirds of articles required a subscription. Abstracts were sufficient for study metadata ($F_1$ = 0.967–0.981) but not for tracts ($F_1 = 0.418$ with abstracts versus 0.670 with full text). This likely reflects reporting convention rather than model limitation: abstracts report headline effects, while studies examining many tracts list them in the results, consistent with text-mining analyses showing that anatomical detail is concentrated in full text rather than abstracts (Cohen et al., 2010; Westergaard et al., 2018). These results support a two-pass design, in which abstract-level extraction is applied across the literature for metadata and screening, and full-text extraction is reserved for retrievable articles where anatomical detail is needed. With the vocabulary, the four GPT-5 models reached similar tract $F_1$ (0.65–0.67), although GPT-5.4-mini cost six times as much as GPT-5.6-luna without higher accuracy. Because API cost depends on the number of output tokens, token use should be weighed alongside accuracy when choosing a model to scale extraction to thousands of articles.

Several limitations apply. The corpus was restricted to dementia, so generalization to other disease domains is untested. The vocabulary resolves inconsistent naming but not inconsistent delineation, which is where the field disagrees most (Schilling et al., 2021). For example, studies using TractSeg, the JHU ICBM-DTI-81 atlas and manual ROI dissection may all report the superior longitudinal fasciculus while measuring spatially different structures. Finally, all evaluated models came from a single proprietary family; open-weight models should be tested, given their advantages for reproducibility and cost.

The absence of a synthesis framework has shaped what the field can ask of white matter. To date, the most comprehensive account of WM function was built by projecting fMRI meta-analytic maps onto white matter through patterns of stroke disconnection, rather than from the diffusion literature itself (Thiebaut de Schotten et al., 2020). Conversely, fMRI research benefits from robust community reporting standards (Nichols et al., 2017), shared coordinate conventions, and the collaborative platforms built around them (Kent et al., 2026; Yarkoni et al., 2011)—an infrastructure made scalable primarily through automated text extraction. For WM, text extraction remains the definitive bottleneck. The benchmark, vocabulary, and processing pipeline introduced here directly resolve this bottleneck, establishing a foundation to apply automated extraction across the literature and aggregate tract-level findings into comprehensive meta analyses.

# 4. Methods

Automated synthesis of the WM literature faces three main obstacles. First, tract-level findings are reported as narrative prose rather than in a structured form comparable to the stereotaxic coordinates that support automated synthesis in fMRI. Second, tractography researchers do not agree on the delineation and nomenclature of white-matter tracts i.e the same pathway is described under different names, and a single tract is divided into different subunits across studies. Third, while LLMs have seen success in information extraction in other domains, and in neuroimaging in the case of fMRI, their application to WM has been limited, and building these automated systems for WM studies requires benchmark datasets, which currently do not exist. In this study, we address the above challenges in the following ways. We describe our benchmark dataset, created by manually annotating a corpus of articles on WM studies focusing on dementia (Section 4.1, Benchmark dataset). We define a fixed extraction schema specifying the variables relevant to WM synthesis (Section 4.1 and Table 2). We describe our pipeline for collecting published articles from PubMed and parsing them into text organized by scientific section (abstract, introduction, methods, results and discussion) (Section 4.2, Document processing), and describe how the full pipeline uses LLMs to automate the extraction of the predefined schema variables (Section 4.4, Large language models). We also describe our approach to standardizing heterogeneous WM tract terms using a curated WM look-up table (LUT) (Section 4.3, Developing a white matter nomenclature schema). Finally, we describe how we evaluated our extraction pipeline (Section 4.5, LLM performance evaluation) and how we estimated the complexity of each extraction task (Section 4.6, Estimation of task complexity).

The pipeline (see Supplementary Figure S2) is organized as a workflow that begins with a Pubmed query for WM studies related to dementia and the output is a filled JSON record containing the variables our predefined schema specified as relevant to WM synthesis. In the first step, we prepare the text for the LLMs to process. We parse the retrieved WM articles into structured, machine-readable text organized by conventional article sections. We then pass to the LLMs four inputs: the parsed text, the curated WM tract look-up table, a system prompt instructing it on the extraction task, and the required output format defined by the schema. We then evaluate the performance of the LLMs against the reference annotations. Below we describe each individual step in this workflow.

## 4.1 Benchmark dataset

The dataset used in our experiments is built from published articles and is treated as the reference standard for model performance comparisons. To develop an extraction pipeline for WM findings from published WM articles, we needed a set of ground-truth annotations to form a reference set. No such data currently exist for WM synthesis, and tract-level findings are not reported consistently in a format that can be harvested automatically. We built one from scratch, by reading the contents of the articles and recording them by hand. We built our dataset from WM studies on dementia, a domain in which white matter pathology is an established biomarker with alterations replicated across many tracts and cohorts (Delli Pizzi et al., 2015; Mahoney et al., 2014). To retrieve these studies, we searched PubMed (https://pubmed.ncbi.nlm.nih.gov), maintained by the US National Library of Medicine, with the keywords "MRI", "DTI" and "Dementia", restricted to English-language articles published between 2000 and 2024 with a full-text link indexed in PubMed. The query returned 622 research articles. We then defined 14 variables relevant to WM synthesis for extraction from each article: use of DTI (whether the study used diffusion tensor imaging); article type (e.g. original research, review, or meta-analysis); study population (human or non-human); dementia focus (whether the study investigated dementia-related diseases or disorders); disorders studied; WM tracts studied; statistical methods (e.g. t-test or ANOVA); neuroimaging software (e.g. FSL); imaging modality (e.g. diffusion MRI); diffusion measures (e.g. FA or MD); group comparisons (e.g. Alzheimer’s disease versus healthy controls); reported WM changes (e.g. increased FA in a specified tract in the Alzheimer’s disease group); brain template; and presence of reported peak coordinates. Five undergraduate research assistants at the University of Texas at Austin were trained to annotate these variables manually under graduate-student supervision.

| Category | Target variable | Description |
| --- | --- | --- |
| **Study characteristics** | Article type | Does the article report an original study, a systematic review or a meta-analysis? |
| | study population | Does the study involve humans, non-human subjects, or both? |
| | Dementia focus | Does the study investigate dementia or related conditions? |
| | Disorders studied | If the study is primarily on dementia and related diseases, which ones are studied, e.g. Alzheimer's disease, mild cognitive impairment (MCI)? |
| **Technical and imaging parameters** | Imaging modality | Which neuroimaging modalities does the study use, e.g. dMRI, anatomical MRI? |
| | Use of DTI | Does the study use diffusion tensor imaging? |
| | Diffusion measures | Which diffusion measures are examined, e.g. fractional anisotropy (FA), mean diffusivity (MD), or axial diffusivity (AD)? |
| | Analysis software | Which neuroimaging analysis software does the study use, e.g. FSL, MRtrix3? |
| | Spatial normalization template | Which spatial normalization template was used to align the individual brain scans, e.g. MNI? |
| **Anatomical and statistical outcomes** | White matter tracts studied | Which white matter tracts does the study examine, e.g. superior longitudinal fasciculus, cingulum bundle? |
| | Group differences | Which group differences does the study focus on, e.g. healthy controls vs. MCI? |
| | Statistical methods | Which statistical analysis techniques does the article report, e.g. ANOVA, chi-squared test? |
| | Significant effects | Which significant effects are reported in the results section, e.g. reduced FA in the AD group in superior longitudinal fasciculus ($p < 0.01$)? |
| **Other parameter** | Peak coordinates reported | Does the article report x, y, z coordinate peaks in the main text, supplementary material or appendix? |

**Table 2: Target variables for manual annotation of white matter research articles.** Graduate students defined 14 variables covering study characteristics, technical and imaging parameters, anatomical and statistical outcomes, and coordinate reporting. Five trained undergraduate research assistants annotated the articles under graduate-student supervision to create the reference dataset.

Table 2 shows the 14 variables that we selected for manual annotation, described in four categories. Annotating 622 articles for 14 variables yielded close to 8,700 data points for our experiments. Each variable posed a different challenge and a different level of annotation difficulty. The study characteristics were the simplest variables to annotate, and we expected them to be the simplest for the LLMs. Annotation here required identifying whether the article reported an original study, a systematic review or a meta-analysis; whether the study used human participants or an animal model; whether its main focus was dementia or a related disease such as Alzheimer's disease; and which brain disorder was studied. Most of this information was presented in the abstract or was identified by scanning the full text. The technical and imaging parameters and the anatomical and statistical outcomes posed medium to high difficulty for the annotators. In particular, White matter studies use a variety of image acquisition and alignment methods, a variety of neuroimaging analysis and visualization software, and a variety of statistical approaches. Different studies examine different white matter tracts, report those tracts using different terms, segment them with different tractography tools and different templates, and report their results in narrative form deep in the results section rather than in a standard format. The main results and significant results reported in the articles vary in the same way, depending on the methodological approach the authors take. Some report tract-level findings, others whole-brain findings, and others group comparisons. These variables required a good understanding of both neuroscience and the language used in neuroimaging, and a reading of the full text. The task is time consuming and prone to human error. Importantly, all undergraduate annotators received training before beginning, and were closely supervised by the first author and the senior authors. It is worth noting, because the main focus of the paper was WM, we placed more emphasis on the annotation of the white matter tracts. As noted above, a single study covers a number of tracts, in some cases up to 15, all named with different terminology and all reported in variable formats, some in tables and others in plain narrative. White matter tracts were annotated in three stages. The first stage was a training stage using the first 100 articles, after which the annotators were cleared to annotate the remaining articles. In the second stage, the first author reviewed all annotations. In the third stage, each annotator re-checked an article annotated by a different annotator. And while the annotation of all 14 variables was thorough, we understand human data annotation is not error free. Nevertheless, we treat our annotations as the reference standard for model performance and make them available on GitHub (see Data and code availability).

## 4.2 Document processing

In the above section we detailed how the reference dataset for model comparison was created. Here we describe the first step of preparing the text that the LLMs see for extraction. Following the retrieval of the relevant articles indexed in PubMed (described above), all unique PubMed IDs (PMIDs) were recorded. The next step was to download the 622 articles. Accessibility differed across the corpus: about a third of the articles were open access and needed no licence to access and download, while the rest were paywalled and required a licence. For the paywalled articles, we used the University of Texas at Austin institutional subscriptions to download them locally. All articles were downloaded in PDF format. One challenge with PDFs is that the text is unstructured and not readily machine-readable as input to LLMs. PDFs also do not consistently preserve the structural format used conventionally in scientific articles (abstract, introduction, methods, results and discussion). We then parsed all the articles with a custom Python script based on GROBID (Lopez, 2009), which returns structured XML/TEI, and organised the output in JSON by article section.

## 4.3 Developing a white matter nomenclature schema

The wide application of LLMs across fields for different natural language processing (NLP) tasks such as information extraction can be attributed to their inherent capacity to interpret text, including long text, as a result of their extensive training. However, when applied to neuroscience research, for example to extract findings from WM studies, the task is more challenging than conventional information extraction. This is for a number of reasons. First, in functional neuroimaging, whole-brain studies conventionally report coordinate peaks in tables, which makes them straightforward to harvest automatically using LLMs and other NLP techniques (Dockès et al., 2020; Yarkoni et al., 2011), whereas the majority of WM studies report tract level findings in narrative form in the results section rather than in tables. A second problem, for humans and LLMs alike, is the inconsistency in tract terminology (Bullock et al., 2022) and delineation. For example, the posterior arcuate fasciculus and the vertical occipital fasciculus are treated as separate tracts by some authors (Catani et al., 2005; Yeatman et al., 2014), and debate on their anatomical delineation is not yet settled (Weiner et al., 2017). Similarly, some researchers divide the superior longitudinal fasciculus (SLF) into three subcomponents, SLF I–III ((Liang et al., 2022; Thiebaut de Schotten et al., 2011)), whereas others treat the arcuate fasciculus as a fourth subdivision, SLF IV (Makris et al., 2005).

Automated synthesis of WM studies requires these inconsistencies in tract naming to be addressed first. To address this gap, we constructed a WM tract look-up table linking the tract names used in the literature to canonical tracts, together with their variants and researchers specific synonyms. We aggregated tract names from tractography atlases such as the JHU ICBM-DTI-81 atlas (Mori et al., 2008), from tractography segmentation pipelines such as TractSeg (Wasserthal et al., 2018) and from the WM literature (Bullock et al., 2022). All sources were cross-referenced with the Uberon (Mungall et al., 2012) and SNOMED CT (Donnelly, 2006) biomedical ontologies to ensure the accuracy of the tract names entered in the table. This produced a curated look-up table of 122 white matter tract terms. Each entry records a preferred name established by consensus across the sources stated above, a definition derived from the Uberon ontology and the WM literature, synonyms which refer to the alternative names commonly used in place of the preferred name, related names which are mostly historical terms (for example Latin forms no longer in common use), and the source from which the tract name was derived. Table 3 shows two example entries from the look-up table. We provide the full look-up table on GitHub (see Data and code availability).

| | |
|---|---|
| corpus callosum | Preferred name: corpus callosum |
| | SNOMED CT ID: 362354006 |
| | Uberon ID: 0002336 |
| | Definition: The largest commissural white matter structure of the brain, connecting homologous and heterologous regions of the left and right cerebral hemispheres via approximately 200-300 million myelinated axons; subdivided from anterior to posterior into the rostrum, genu, body, isthmus, and splenium. |
| | Synonyms: callosal commissure |
| | Sources: ICBM-DTI-81; Bullock et al., 2022, Uberon |
| internal capsule | Preferred name: internal capsule |
| | SNOMED CT ID: 730172000 |
| | Uberon ID: 0001887 |
| | Definition: Large paired white matter structure positioned between the caudate nucleus and thalamus medially and the lentiform nucleus laterally; carries all ascending and descending projection fibers between the cerebral cortex and subcortical structures including the thalamus, brainstem and spinal cord. Divided into the anterior limb, genu, and posterior limb, with retrolenticular and sublenticular extensions. |
| | Synonyms: capsula interna |
| | Sources: ICBM-DTI-81, Uberon |

**Table 3: Representative entries from the white matter tract look-up table.** Each entry in the look-up table carries the preferred WM tract name, cross-referenced identifiers from biomedical ontologies (SNOMED CT and Uberon), an anatomical definition, the documented synonyms used for normalization, and the sources in which the record appears i.e tractography atlases (e.g. ICBM-DTI-81), segmentation pipelines (e.g. TractSeg) and WM literature sources (e.g. Bullock et al., 2022). The full look-up table is provided on GitHub (see Data and code availability).

## 4.4 Large language models

### 4.4.1 Model configuration

The present work focused on current GPT-family models from OpenAI: GPT-4o-mini, GPT-5-mini, GPT-5.4-mini, GPT-5.4-nano and GPT-5.6-luna. We first converted each article PDF into JSON text organized by the conventional scientific sections (abstract, introduction, methods, results and discussion) and submitted it to the model as a single chat-completion request. We accessed the models in Python using the OpenAI API, which allowed us first to use their capabilities programmatically without retraining, and second to request structured JSON output rather than free text. We fixed the temperature at 1 across the five models, as the GPT-5 reasoning model APIs do not accept other values, and set the seed to 12345 for reproducibility. Reasoning effort was set to medium for the four reasoning models and left at its default for GPT-4o-mini, which does not accept the parameter. All other sampling parameters (top-p, output length cap etc) were left at their API defaults. Sending requests sequentially is slow, as most of the elapsed time is spent waiting for a response before the next request is issued. The OpenAI API supports concurrent requests, so multiple articles can be submitted at once. To speed up extraction we tested several concurrency levels and settled on concurrent levels between 8 and 25 per model. All experiments were re-run on 24 August 2026. Table 4 lists the model configurations used.

| Model | Snapshots | Context window | Reasoning | Concurrency |
| --- | --- | --- | --- | --- |
| GPT-5.6-luna | gpt-5.6-luna, no dated snapshot | 1,050,000 | Medium | 10 |
| GPT-5.4-nano | gpt-5.4-nano-2026-03-17 | 400,000 | Medium | 10 |
| GPT-5.4-mini | gpt-5.4-mini-2026-03-17 | 400,000 | Medium | 10 |
| GPT-5-mini | gpt-5-mini-2025-08-07 | 400,000 | Medium | 25 |
| GPT-4o-mini | gpt-4o-mini-2024-07-18 | 128,000 | Not supported | 8 |

**Table 4: Model configurations.** The snapshot is a dated model version, which keeps model behaviour consistent across runs; no dated snapshot was available for GPT-5.6-luna, so its outputs may not be exactly reproducible. The context window is the maximum number of tokens (input plus output) the model can handle in a single request. Reasoning effort controls how much internal computation the model performs before returning a final answer: higher settings let the model work through the task at greater length, lower settings return an answer after less computation. We used the medium setting. Concurrency controls the number of requests that can be sent to the model at the same time. High concurrency results in faster execution of the task, without affecting the accuracy of the task. We settled on concurrency levels between 8 and 25 to allow faster extraction, while also staying within the APIs requests per minute limits.

### 4.4.2 Prompting strategy

We used zero shot prompting for all our runs. In zero shot prompting (Brown et al., 2020) the model performs a task without seeing any examples. We provided the task in natural language description and provided no input and output demonstration of the extraction task itself. Each LLM task request comprised a single system message and a single user message. The user message consists of the articles text in JSON format, organized by articles sections. The system message on the other hand specified four things: description of the task (e.g you are neuroimaging information extraction, extract specific details from the text to populate the JSON schema below), the input format description, the expected output schema with per field examples, and global rules the LLM was required to follow (e.g extract only what is stated in the text; return an empty list for absent fields; exclude grey-matter and generic regions from tract fields; emit valid JSON). Example of the system prompt used in the extraction of WM tracts is provided below.

```
You are an expert information-extraction specialist for neuroimaging literature.
Input: A JSON object with a 'body' field containing the article text, clearly
  labeled with "Title:", "Abstract:", "Keywords:", and "Body:".
Goal:
- Extract specific details from the text to populate the JSON schema below.
- Adhere strictly to the controlled vocabularies provided.
- Return ONLY valid JSON. Do not include markdown formatting or conversational text.
Output Schema
```

```
- whitematter_tracts: [List of strings]
- Disease_study: [List of strings]
- subjects: [List of strings]
- imaging_modalities: [List of strings]
- patient_groups: [List of strings]
<remaining fields>
Global Rules
1. No Guesswork: Capture only information clearly stated in the text.
2. Specificity: Do not include generic brain regions for tract names.
3. Valid JSON: Output must be a valid JSON object.
...
White matter tracts extraction:
Only if the study is a HUMAN research paper, report ALL specific white matter tracts studied, using this controlled vocabulary. Normalize spelling to match these labels exactly: <white matter controlled vocabulary>
Example Output
{"patient_groups": ["Alzheimer's disease", "Healthy controls"],
  "whitematter_tracts": ["Corpus Callosum", "fornix"],
  "subjects": ["humans"],
  ...
}
```

### 4.4.3 Information extraction

To extract the target schema variables from the articles corpus, we submitted the system prompt together with the parsed article text in JSON part (Section 4.4.2), one request per article and the LLMs returned structured JSON record covering all 14 variables per article. The requests were made via the APIs concurrently at per model rate given in Table 4. As LLMs APIs requests can fail due to interruptions such as API errors, and connection timeouts, we implemented resume and retry logic. Failed requests were retried up to five times, and the completed records were written incrementally so that a run could resume from the last successful article rather than beginning from scratch each time we have had a failure. All model responses parsed as valid JSON, with zero parse failures across all five models. All article text were within the smallest model context window (128,000 tokens for GPT-4o-mini), and therefore no article text was truncated. We also recorded input, output and reasoning token counts (for the reasoning models) from the API usage for each record per model.

## 4.5 LLM performance evaluation

The LLM performance was evaluated using multiple complementary metrics to assess the extraction capability of the five LLMs: accuracy, precision, recall, $F_1$ score, and the Jaccard index.

**Accuracy** quantifies the proportion of predicted labels from the LLM matching the true labels from the ground truth set. For $N$ articles with reference labels $y_i$ and predictions $\hat{y}_i$, $accuracy = \frac{1}{N}\sum_{i=1}^{N} 1\left[\hat{y}_i = y_i\right]$.

**Precision, recall and $F_1$.** To capture both false positives (FP; incorrect LLM extractions) and false negatives (FN; missed extractions) alongside true positives (TP; correct LLM extractions), we calculated precision, which is the proportion of predicted positive labels that were correct given by $Precision = \frac{TP}{TP+FP}$ and recall which measures how many of the reference positive labels were recovered given by $Recall = \frac{TP}{TP+FN}$ and $F_1$ which is their harmonic mean given by $F1 = 2 \times \frac{Precision \times Recall}{Precision + Recall}$. All reported $F_1$ scores are micro-averaged.

**Bootstrapping method.** For all performance metrics, we used a non-parametric bootstrap procedure (Efron & Tibshirani, 1994) to calculate both the p-values and the confidence intervals. In all cases, we performed n=10,000 iterations with replacement, computing 95% confidence intervals using the percentile method (i.e., the 2.5th and 97.5th percentiles) the two-sided p-values were obtained from the bootstrap distribution of the paired difference using the adjusted method (North et al., 2002). Raw p-values were adjusted with the Benjamini–Hochberg procedure to control the false discovery rate (Benjamini & Hochberg, 1995), and results are reported as *q*-values.

## 4.6 Estimation of task complexity

The performance metrics described above quantify per-variable extraction performance but do not tell us which variables are easier or harder for the LLMs to extract. To relate extraction difficulty to model performance, we computed a composite complexity score for each of the evaluated variables. The score is calculated from the reference labels, independently of the LLM outputs. For variable $v$, let $Y_i^v$ denote the set of reference labels for article $i$, and let $n_v$ be the number of articles contributing to $v$. We estimate the difficulty for specific variable extraction using four features. The size of the label space which is the number of distinct labels the variable takes across the corpus given by $L_v = \left| \bigcup_{i=1}^{n_v} Y_i^v \right|$, the label cardinality which is the mean number of reference labels per article: $C_v = \frac{1}{n_v} \sum_{i=1}^{n_v} \left| Y_i^v \right|$, label entropy which is the Shannon entropy (Shannon, 1948) which measures the reference label distribution diversity and imbalance given by $H_v = - \sum_k p_k log_2 p_k$ where $p_k$ is the relative frequency of label *k* across all reference annotations for the variable; $= \frac{n_k}{\sum_{i=1}^{N} |Y_i|}$ and answer length which is the mean character length of the reference labels, a proxy for output verbosity $A_v = \frac{1}{N} \sum_{i=1}^{N} len(Y_i)$. Then each feature was min–max normalized given as $\widetilde{X}_v = \frac{X_v - \min_u X_u}{\max_u X_u - \min_u X_u} \quad X \in \{L, C, H, A\}$. The complexity score was calculated as the unweighted mean of the four normalized features: $Complexity_v = \frac{1}{4} \left( \widetilde{L}_v + \widetilde{C}_v + \widetilde{H}_v + \widetilde{A}_v \right)$, so that 0 denotes the simplest and 1 the most complex variables (worked examples in Supplementary Note S1).

## Acknowledgements

We thank Melanie Collier, Advaita Puri, Ariana Azimi, Ciara Burns and Amy Mai, undergraduate research assistants at the University of Texas at Austin, for annotating the corpus. This research was supported by the following grants: Wellcome (grant no. 226486/Z/22/Z, Principal Investigator F. Pestilli); NIH NINDS UM1NS132207: Center for Mesoscale Connectomics (Principal Investigator K. Ugurbil); Data Coordination Center NINDS U24NS140384; and the Amazon Web Services Open Data Sponsorship Program.

## Author contributions

SK, KR, FP designed experiments; KR designed and created the dataset; SK implemented the experiments; SK,KR, AJL, FP designed and implemented the framework for ontology and look up table; SK, FP designed the AI framework; SK wrote the first draft of the paper; SK, KR, FP edited the paper.

## Data and code availability

The annotated corpus of 622 articles, the white-matter tract look-up table, the model predictions, the extraction pipeline and the evaluation code are available at https://github.com/stephenkiilu/wm-llm-benchmark. Because the model outputs are included, all reported metrics, tables and figures can be regenerated from the repository without API access. Bibliographic metadata is derived from PubMed and is redistributed with the annotations. Full-text articles are not redistributed, and PMIDs are provided so that sources can be retrieved.

## Competing interests

The authors declare no competing financial interests.

**Correspondence**
Franco Pestilli pestilli@utexas.edu

# Supplementary material

# A standardized schema for automated meta-analysis of white-matter tracts literature

Stephen Kiilu[1*], Kimberly L. Ray[1*], Austin J. Leigh[1], Franco Pestilli[1,2]

1 Department of Psychology, The University of Texas at Austin, Austin, Texas, USA

2 Department of Neuroscience, Center for Perceptual Systems, Center for Learning and Memory, The University of Texas at Austin, Austin, Texas, USA

* These authors contributed equally to this work.

## Contents

## Supplementary Table S1. Literature search queries

The publication counts shown in **Figure 1** of the main text were obtained from PubMed and the Web of Science Core Collection. **Supplementary Table S1** gives the queries.

| Database | Modality | Results retrieved | Search query |
| --- | --- | --- | --- |
| PubMed | fMRI | 81,372 | ("fMRI"[tiab] OR "functional MRI"[tiab] OR "functional magnetic resonance imaging"[tiab] OR ("BOLD"[tiab] AND ("MRI"[tiab] OR "magnetic resonance"[tiab]))) AND ("brain"[tiab] OR "cerebral"[tiab] OR "white matter"[tiab] OR "Brain"[Mesh]) AND ("1985"[dp] : "2025"[dp]) |
| PubMed | dMRI | 32,404 | ("diffusion MRI"[tiab] OR "diffusion tensor imaging"[tiab] OR "diffusion weighted imaging"[tiab] OR "tractography"[tiab] OR (("DTI"[tiab] OR "DWI"[tiab]) AND ("MRI"[tiab] OR "magnetic resonance"[tiab]))) AND ("brain"[tiab] OR "cerebral"[tiab] OR "white matter"[tiab] OR "Brain"[Mesh]) AND ("1985"[dp] : "2025"[dp]) |
| Web of Science | fMRI | 87,538 | TS=("fMRI" OR "functional MRI" OR "functional magnetic resonance imaging" OR ("BOLD" AND ("MRI" OR "magnetic resonance"))) AND TS=("brain" OR "cerebral" OR "white matter") AND PY=(1985-2025) |
| Web of Science | dMRI | 35,127 | TS=("diffusion MRI" OR "diffusion tensor imaging" OR "diffusion weighted imaging" OR "tractography" OR (("DTI" OR "DWI") AND ("MRI" OR "magnetic resonance"))) AND TS=("brain" OR "cerebral" OR "white matter") AND PY=(1985-2025) |

**Supplementary Table S1.** Search queries used to count fMRI and dMRI publications. Searches were run in July 2026 and both were restricted to publications between 1 January 1985 and 31 December 2025. PubMed queries used title/abstract ([tiab]) terms only, ambiguous abbreviations (BOLD, DTI, DWI) were required to co-occur with an MRI-related term to exclude unrelated usages. Web of Science queries used the Topic field (TS=) within the Web of Science Core Collection (Science Citation Index Expanded, Social Sciences Citation Index and Emerging Sources Citation Index), restricted to the same date range and excluding the Conference Proceedings Citation Index and Book Citation Index to maintain comparability with PubMed’s journal-article coverage.

## Supplementary Figure S1. Extraction $F_1$ against task complexity

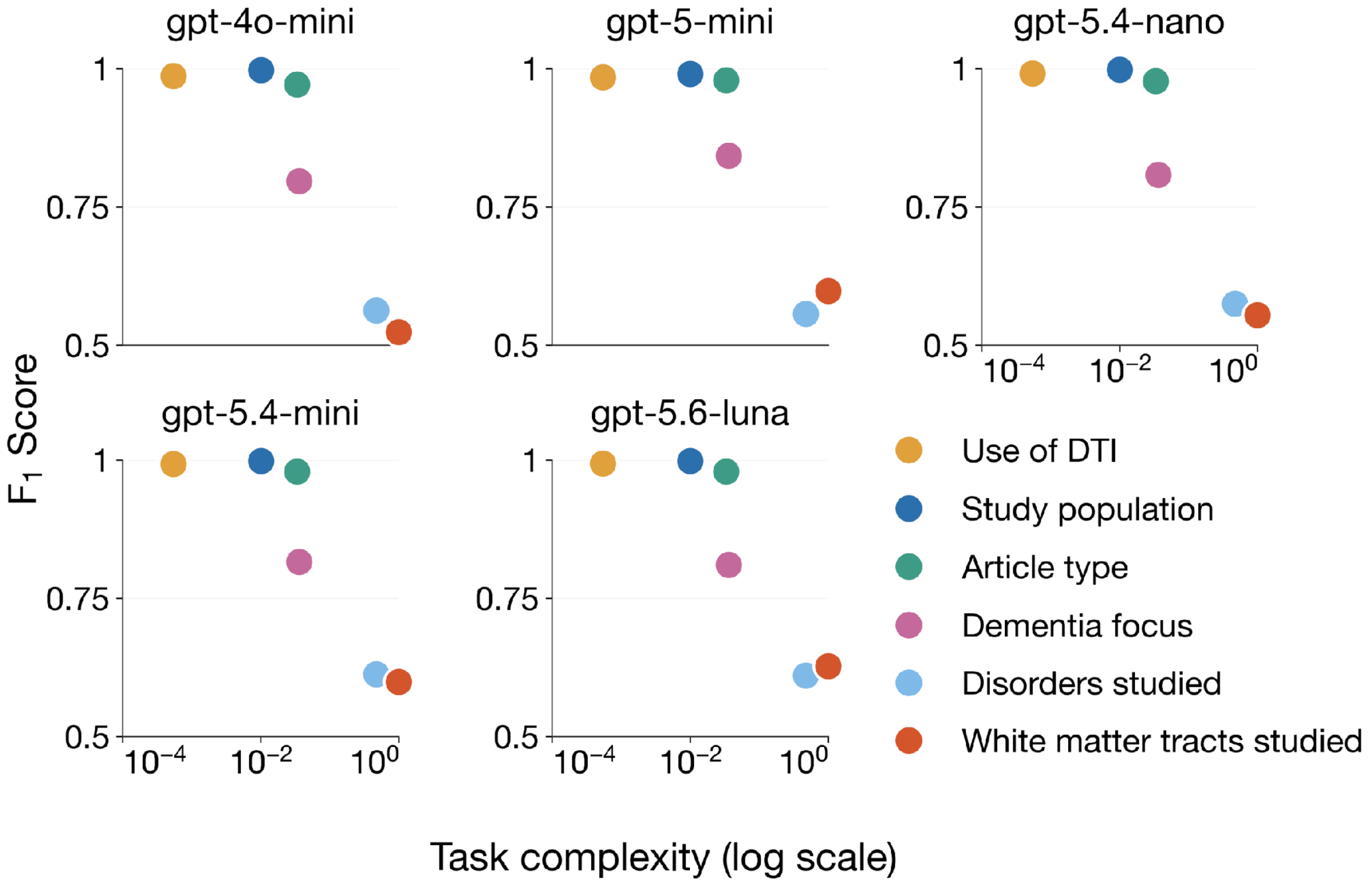

**Supplementary Figure S1.** Extraction $F_1$ decreases with task complexity. $F_1$ of each model on the six extraction fields from the full text, using the prompt without the controlled vocabulary; white matter (WM) tracts are scored on vocabulary identifiers, as in the main text. Task complexity (log scale) is the mean of four min–max-normalized properties of the reference labels: label-space size, labels per article, label entropy and answer length (Methods; Supplementary Note S1). It ranges from 0.001 (use of DTI) to 1.000 (WM tracts studied). $F_1$ ranged from 0.797 to 0.998 for the four single-label fields and from 0.523 to 0.627 for the two multi-label fields.

## Supplementary Note S1. Task complexity score

The task complexity score plotted in **Supplementary Figure S1** is computed from the reference annotations alone, independently of any model output, so that the relationship between complexity and extraction performance is not circular. All $F_1$ values in this note are from the prompt without the controlled vocabulary.

### S1.1 Definition

For each variable $v$, with reference label sets $Y_1, \ldots, Y_N$ over $N$ articles, we computed four features.

(1) Label-space size — the number of distinct labels the variable takes:

$$L_v = \left| \cup_{i=1}^{N} Y_i \right|$$

(2) Label cardinality — the mean number of reference labels per article:

$$C_v = \frac{1}{N} \sum_{i=1}^{N} \left| Y_i \right|$$

(3) Label entropy — the Shannon entropy, in bits, of the reference label distribution. Let $n_k$ be the number of occurrences of label $k$ across all reference sets, and let $p_k$ be its relative frequency:

$$n_k = \sum_{i=1}^{N} 1\left[k \in Y_i\right], \qquad p_k = \frac{n_k}{\sum_j n_j} \text{ ; then } H_v = - \sum_{k=1}^{L_v} p_k log_2 p_k$$

(4) Answer length — the mean character length of the reference answer, with labels joined by commas:

$$A_v = \frac{1}{N} \sum_{i=1}^{N} len\left(join\left(Y_i\right)\right)$$

Here $N$ is the number of articles with a non-empty reference set: 622 for the single-label variables, 474 for disorders studied and 463 for white matter tracts.

## S1.2 Normalization and combination

Each feature is min–max normalized across the six variables, so that every feature spans [0, 1] with 0 at the simplest and 1 at the most complex variable:

$$\tilde{X}_v = \frac{X_v - \min_u X_u}{\max_u X_u - \min_u X_u}, \qquad X \in \{L, C, H, A\}$$

The composite score is the unweighted mean of the four normalized features:

$$Complexity_v = \frac{1}{4}\left(\tilde{L}_v + \tilde{C}_v + \tilde{H}_v + \tilde{A}_v\right)$$

Observed ranges across the six variables were $L \in [2, 84]$, $C \in [1.00, 5.08]$, $H \in [0.10, 4.95]$ bits and $A \in [2.75, 109.29]$ characters. The two extremes illustrate what the score captures.

## S1.3 Simplest variable: use of DTI

A binary decision, with the reference annotation *yes* for 614 of 622 articles and *no* for 8. The label space is minimal ($L = 2$), each article carries exactly one label ($C = 1.00$), and answers average three characters:

$$A = \frac{614 \times 3 + 8 \times 2}{622} = 2.99$$

The near-degenerate class balance gives an entropy close to zero:

$$H = - 0.9871 log_2 0.9871 - 0.0129 log_2 0.0129 = 0.10 \; bits$$

This variable holds the minimum on $L$, $C$ and $H$, so those three normalize to 0. Its answer length is marginally above the corpus minimum of 2.75 characters, held by dementia focus, giving

$$\tilde{A} = \frac{2.99 - 2.75}{109.29 - 2.75} = 0.002$$

The composite score is therefore

$$Complexity = \frac{1}{4}(0 + 0 + 0 + 0.002) = 0.001$$

## S1.4 Most complex variable: white matter tracts

An open-vocabulary set-extraction task. Across the 463 articles with a non-empty reference annotation there are 2,351 tract mentions drawn from 84 distinct tract labels, giving $L = 84$ and

$$C = \frac{2{,}351}{463} = 5.08$$

with $H$ = 4.95 bits and $A$ = 109.29 characters. Each of these is the maximum observed, so all four normalized features equal 1 and the composite score is

$$Complexity = \frac{1}{4}(1 + 1 + 1 + 1) = 1.000$$

These two variables bracket the decline in extraction performance across the complexity scale: all five models approach ceiling on the binary decision ($F_1$ = 0.984–0.994) and fall to $F_1$ = 0.523–0.627 on tract extraction.

## Supplementary Table S2. Effect of the controlled vocabulary on tract extraction

| Model | Vocabulary | Precision | Recall | $F_1$ [95% CI] | Preferred names (%) | Unmatched names (%) |
| --- | --- | --- | --- | --- | --- | --- |
| GPT-4o-mini | Without | 0.556 | 0.494 | 0.523 [0.495, 0.551] | 65.6 | 26.9 |
| | With | 0.563 | 0.510 | 0.535 [0.507, 0.563] | 70.6 | 22.5 |
| GPT-5-mini | Without | 0.526 | 0.693 | 0.598 [0.574, 0.623] | 65.6 | 22.5 |
| | With | 0.579 | 0.759 | 0.657 [0.634, 0.680] | 100.0 | 0.0 |
| GPT-5.4-mini | Without | 0.552 | 0.655 | 0.599 [0.573, 0.625] | 71.4 | 16.1 |
| | With | 0.602 | 0.748 | 0.667 [0.644, 0.690] | 99.9 | 0.0 |
| GPT-5.4-nano | Without | 0.512 | 0.605 | 0.554 [0.526, 0.581] | 60.6 | 24.9 |
| | With | 0.598 | 0.722 | 0.654 [0.630, 0.678] | 99.2 | 0.2 |
| GPT-5.6-luna | Without | 0.604 | 0.652 | 0.627 [0.604, 0.649] | 80.0 | 11.0 |
| | With | 0.598 | 0.760 | 0.670 [0.646, 0.692] | 99.9 | 0.0 |

**Supplementary Table S2.** Effect of the controlled vocabulary on white matter tract extraction. Precision, recall and micro-$F_1$ over tract labels mapped to vocabulary entries, for the 463 articles whose reference lists at least one tract; $F_1$ 95% CIs from 10,000 bootstrap resamples of articles (Figure 2a). Preferred names, percentage of all tract names returned by the model that match a preferred vocabulary name exactly; unmatched names, percentage that match no vocabulary name or synonym and therefore cannot be scored as correct. With the vocabulary, recall improved for all five models, and unmatched names fell to ≤0.3% for the GPT-5-series models (22.5% for GPT-4o-mini).

## Supplementary Table S3. Extraction $F_1$ by input section

**Supplementary Table S3** reports $F_1$ for GPT-5.6-luna with the controlled vocabulary for the 14 section inputs and the full text, the reference condition. **Figure 2c** of the main text shows seven of these inputs.

| Source section | Use of DTI | Study population | Dementia focus | Article type | Disorders studied | White matter tracts studied |
| --- | --- | --- | --- | --- | --- | --- |
| Abstract | 0.971*** [0.961, 0.980] | 0.981*** [0.973, 0.989] | 0.803 [0.773, 0.833] | 0.967** [0.953, 0.979] | 0.619 [0.581, 0.655] | 0.418*** [0.378, 0.457] |
| Methods | 0.955*** [0.942, 0.966] | 0.951*** [0.938, 0.964] | 0.786 [0.754, 0.817] | 0.938*** [0.922, 0.953] | 0.608 [0.571, 0.644] | 0.475*** [0.434, 0.514] |
| Results | 0.936*** [0.921, 0.950] | 0.933*** [0.918, 0.948] | 0.745** [0.710, 0.778] | 0.931*** [0.914, 0.946] | 0.591 [0.553, 0.630] | 0.560*** [0.530, 0.589] |
| Discussion | 0.932*** [0.916, 0.946] | 0.928*** [0.912, 0.943] | 0.744** [0.708, 0.777] | 0.917*** [0.898, 0.934] | 0.592 [0.554, 0.629] | 0.508*** [0.477, 0.540] |
| Abstract + Methods | 0.992 [0.986, 0.997] | 0.994* [0.989, 0.998] | 0.796 [0.765, 0.825] | 0.975 [0.963, 0.986] | 0.609 [0.572, 0.645] | 0.575*** [0.542, 0.606] |
| Abstract + Results | 0.989 [0.983, 0.994] | 0.993* [0.988, 0.997] | 0.790 [0.758, 0.819] | 0.976 [0.964, 0.987] | 0.616 [0.579, 0.653] | 0.609*** [0.581, 0.636] |
| Abstract + Discussion | 0.990 [0.984, 0.995] | 0.991** [0.985, 0.997] | 0.806 [0.776, 0.835] | 0.977 [0.965, 0.987] | 0.625 [0.589, 0.662] | 0.576*** [0.546, 0.605] |
| Methods + Results | 0.968*** [0.957, 0.978] | 0.964*** [0.953, 0.975] | 0.776** [0.744, 0.807] | 0.949*** [0.933, 0.963] | 0.593 [0.556, 0.630] | 0.641*** [0.615, 0.666] |
| Methods + Discussion | 0.962*** [0.951, 0.973] | 0.960*** [0.948, 0.972] | 0.770** [0.736, 0.801] | 0.945*** [0.929, 0.960] | 0.598 [0.562, 0.634] | 0.605*** [0.577, 0.632] |
| Results + Discussion | 0.957*** [0.945, 0.968] | 0.954*** [0.941, 0.966] | 0.767** [0.733, 0.798] | 0.941*** [0.925, 0.956] | 0.595 [0.557, 0.633] | 0.603*** [0.576, 0.629] |
| Abstract + Methods + Results | 0.993 [0.988, 0.997] | 0.993** [0.988, 0.997] | 0.798 [0.767, 0.827] | 0.976 [0.964, 0.987] | 0.612 [0.577, 0.647] | 0.663 [0.638, 0.687] |
| Abstract + Methods + Discussion | 0.992 [0.986, 0.997] | 0.993* [0.988, 0.997] | 0.804 [0.774, 0.834] | 0.975 [0.963, 0.986] | 0.616 [0.579, 0.652] | 0.643* [0.616, 0.668] |
| Abstract + Results + Discussion | 0.990 [0.984, 0.995] | 0.996 [0.991, 0.999] | 0.799 [0.768, 0.827] | 0.977 [0.965, 0.988] | 0.618 [0.581, 0.654] | 0.626*** [0.600, 0.651] |
| Methods + Results + Discussion | 0.968*** [0.957, 0.978] | 0.965*** [0.954, 0.976] | 0.773** [0.741, 0.804] | 0.950*** [0.935, 0.964] | 0.592 [0.555, 0.629] | 0.649** [0.624, 0.673] |
| Full text | 0.994 [0.989, 0.998] | 0.998 [0.996, 1.000] | 0.807 [0.777, 0.835] | 0.977 [0.965, 0.989] | 0.608 [0.572, 0.644] | 0.670 [0.646, 0.692] |

**Supplementary Table S3.** Extraction $F_1$ by input section. GPT-5.6-luna with the controlled tract vocabulary in the prompt. Cells report the $F_1$ score with its 95% bootstrap confidence interval in brackets. Asterisks denote FDR-adjusted q-values for the comparison of each section combination against the full-text reference. *** $q < 0.001$, ** $q < 0.01$, * $q < 0.05$; absence of an asterisk indicates no significant difference from full text ($q \geq 0.05$). Full text serves as the reference condition and is not tested against itself.

## Supplementary Table S4. $F_1$ with the abstract versus the full text

| Field | Abstract $F_1$ | Full-text $F_1$ | $\Delta F_1$ | 95% CI for $\Delta F_1$ |
|---|---|---|---|---|
| Use of DTI | 0.971 | 0.994 | +0.023 | [0.014, 0.032] |
| Study population | 0.981 | 0.998 | +0.017 | [0.010, 0.025] |
| Dementia focus | 0.803 | 0.807 | +0.004 | [−0.018, 0.025] |
| Article type | 0.967 | 0.977 | +0.011 | [0.004, 0.018] |
| Disorders studied | 0.619 | 0.608 | −0.011 | [−0.029, 0.008] |
| White matter tracts studied | 0.418 | 0.670 | +0.252 | [0.209, 0.295] |

**Supplementary Table S4.** $F_1$ with the abstract versus the full text as input. GPT-5.6-luna with the controlled vocabulary. $\Delta F_1$ = full text – abstract; 95% CIs from a paired bootstrap (10,000 resamples of the 622 articles; 463 for white matter tracts). The full text improved WM tract extraction most ($\Delta F_1 = +0.252$) and improved use of DTI, study population and article type slightly; differences for dementia focus and disorders studied were not significant (CIs include zero).

# Supplementary Figure S2. Extraction pipeline

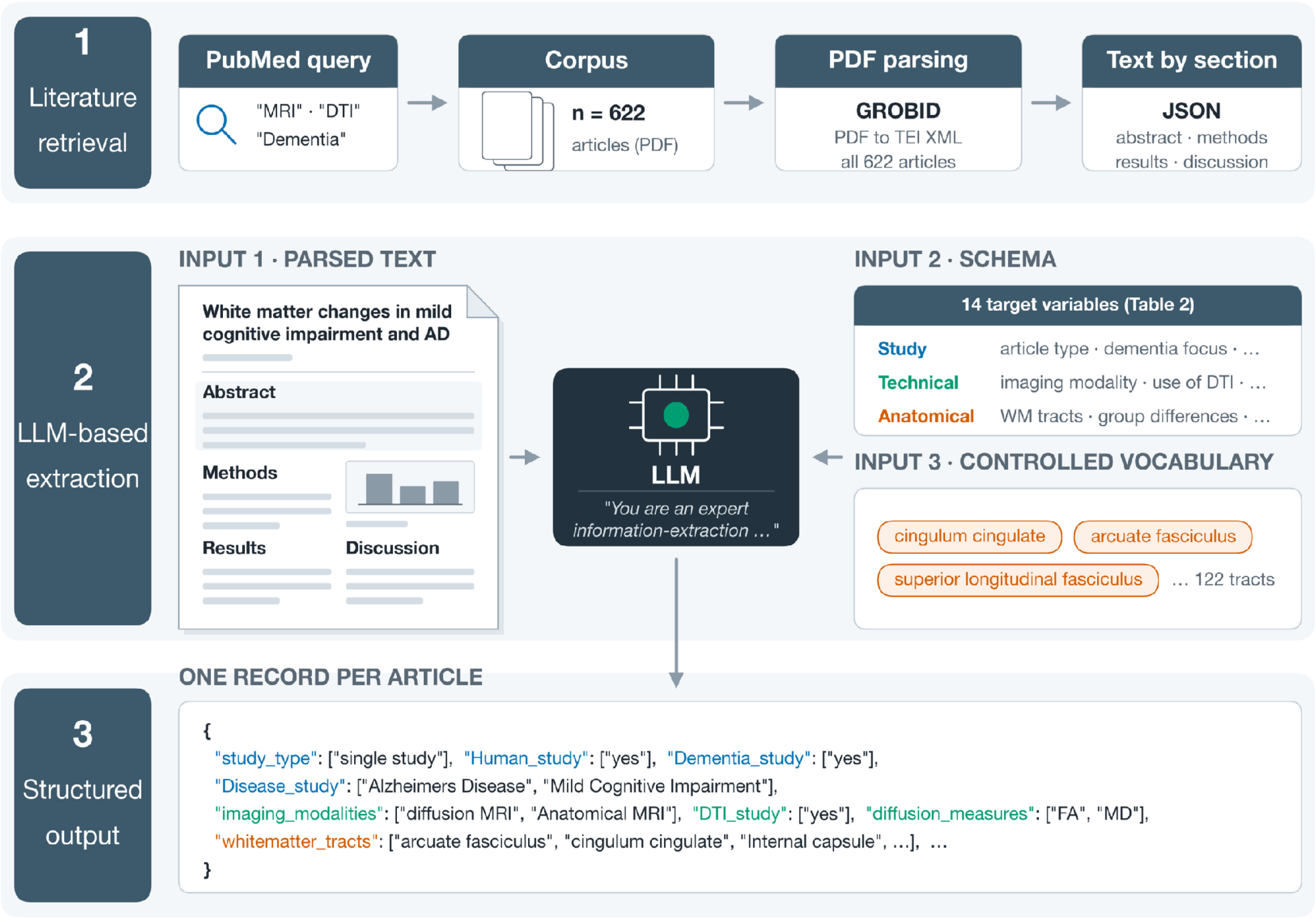

**Supplementary Figure S2.** Extraction pipeline. (1) Retrieval: a PubMed search (“MRI”, “DTI” and “Dementia”; English-language articles, 2000–2024, with a full-text link) returned 622 articles. All articles were parsed from PDF with GROBID (Lopez, 2009) into TEI XML and organized in JSON by article section. (2) Extraction: each model received the parsed text and a system prompt defining the schema variables and, in the vocabulary condition, the 122 preferred tract names of the controlled vocabulary, which is linked to Uberon and SNOMED CT; one request per article. (3) Output: one JSON record per article, with tract names drawn from the vocabulary.